# Radial and rotational shear in spatial phase-shifting shearography for the inspection of bonded joints and cylindrical surfaces

**VALENTIN BASTGEN,[1,5,*] GEORG VON FREYMANN,[2,3,4] AND MICHAEL SCHUTH[5]**

[1] *Department of Physics, RPTU University Kaiserslautern-Landau, Kaiserslautern, Germany*
[2] *Institute of Photonic Systems and Technologies, Leibniz University Hannover, Germany*
[3] *Cluster of Excellence PhoenixD, Leibniz University Hannover, Germany*
[4] *Fraunhofer Institute for Industrial Mathematics ITWM, Kaiserslautern, Germany*
[5] *Department of Engineering and Technology Center OGKB, University of Applied Sciences Trier, Germany*
*bastgenv@hochschule-trier.de

**Abstract:** We present a spatial phase-shifting shearography setup employing radial shear, realized by a Galilean lens arrangement in a Mach-Zehnder interferometer. Compared with conventional linear shear configurations, radial shear is particularly suited for detecting circumferentially oriented defects, such as delaminations along circular bond lines, as demonstrated on radially bonded rubber-metal joints. Extending the setup by a conical mirror with a 90° apex angle enables the inspection of the entire lateral surface of cylindrical specimens in a single measurement, where rotational and radial shear correspond to circumferential and axial shear on the lateral surface, respectively. Measurements on cylindrical specimens containing subsurface grooves demonstrate the direction-dependent sensitivity.

## 1. Introduction

Shearography, also referred to as electronic speckle pattern shearing interferometry (ESPSI), is an optical non-destructive testing method that operates contactless, provides full-field measurements, and is largely independent of the material under investigation. Recent advances in spatial phase-shifting shearography (SPS) have significantly increased measurement speed, allowing phase information to be acquired at the frame rate of modern imaging sensors. Due to its lower susceptibility to environmental disturbances such as vibrations and temperature fluctuations, SPS is better suited for industrial series inspection under harsh environmental conditions than temporal phase-shifting (TPS) shearography [1], [2], [3], [4]. SPS was therefore selected for the present experimental setup, considering an intended implementation of robot-guided measurements in future and its high potential for automated quality inspection in series production.

The current state of the art in SPS shearography relies on linear shear configurations, typically applied along the $x$-, $y$-, or combined $xy$-directions. In addition, dual-shearing and multi-directional shearing concepts have been developed [5], [6], [7]. The use of linear shear significantly limits the effective measurement area, particularly when inspecting thin-walled rotationally symmetric structures. Consequently, full-surface characterization generally requires multiple measurements at different angular positions. Our previous work [8] describes the generation of rotational shear by adjusting the angular orientation of a Dove prism within a shearographic Mach-Zehnder interferometer. By combining SPS with the virtual double-slit approach introduced by Petry and Schuth [9], the shear magnitude can be adjusted independently of the spatial carrier frequency. This decoupling allows for continuous sensitivity tuning and enhances the flexibility of the measurement system. Previous investigations have shown that rotational shear provides enhanced sensitivity to radially propagating cracks [8]. Furthermore, it enables full-field inspection of rotationally symmetric specimens without compromising the usable measurement area. However, purely rotational shear shows limited sensitivity to defects extending in the circumferential direction. In such cases, a radial shear configuration is considered advantageous, as the induced shear is oriented perpendicular to the dominant defect orientation. Annular and rotationally symmetric adhesive bonds represent a relevant application area for radial shear. In radially bonded rubber-metal assemblies, sealing systems, and comparable multi-material structures, adhesion failures may result in debonding or local delamination at arbitrary circumferential positions. While debonding defects in planar metal-rubber bonded structures have already been successfully detected using conventional shearography employing linear shear [10], annular bonded joints represent a promising application field for radial shear due to the geometric correspondence between the shear direction and the circumferential bond line.

Cylindrical components constitute a further field of application. Fiber-reinforced polymer (FRP) pipes, for example, have gained increasing importance in the oil, gas, and water industries in recent decades [11], resulting in a growing demand for reliable and efficient nondestructive testing methods. Existing TPS-based approaches employ linear shear for the inspection of cylindrical specimens [12], [13]. As a result, several measurements at different rotational positions are required to cover the complete circumference. Arrangements applying conical mirrors in optical metrology were presented in [14]. In shearography, a conical mirror was combined with radial shear for the inspection of inner surfaces [15], where the radial shear is generated by a secondary conical mirror, TPS is applied, and the sensitivity is limited to a single shear direction. In the present work, an internal conical mirror is combined with SPS shearography employing both radial and rotational shear, enabling the inspection of the outer lateral surface of cylindrical specimens, applying axial or circumferential shear depending on the shear configuration.

## 2. Optical implementation of radial shear in spatial phase-shifting shearography

Various approaches for the realization of radial shear have been reported in the literature. An early implementation employs a split lens arrangement to generate two images with different magnifications [16]. A more recent approach based on TPS utilizes a spatial light modulator (SLM) to generate the radial shear [17]. The optical configuration employed in the present work is based on a SPS shearography setup [8]. To generate radial shear, a Galilean lens arrangement is incorporated into one arm of the interferometer, resulting in a relative difference in magnification between the two images superimposed on the camera sensor. The other arm provides the reference without additional magnification. To minimize differences in vergence between the interferometer arms, the object field is collimated using a plano-convex lens with a focal length of 500 mm, positioned approx. 10 mm in front of the first beam splitter. The Galilean lens arrangement consists of a positive achromatic doublet with a focal length of $f_1 = 45 \text{ mm}$ and a negative achromatic doublet with a focal length of $f_2 = -40 \text{ mm}$. The nominal separation between the relevant principal planes of the two lenses is given by $d = f_1 + f_2 = 5 \text{ mm}$ and is experimentally adjusted to minimize residual vergence. The magnification factor of the Galilean lens arrangement is given by

$$M = -\frac{f_1}{f_2}. \tag{1}$$

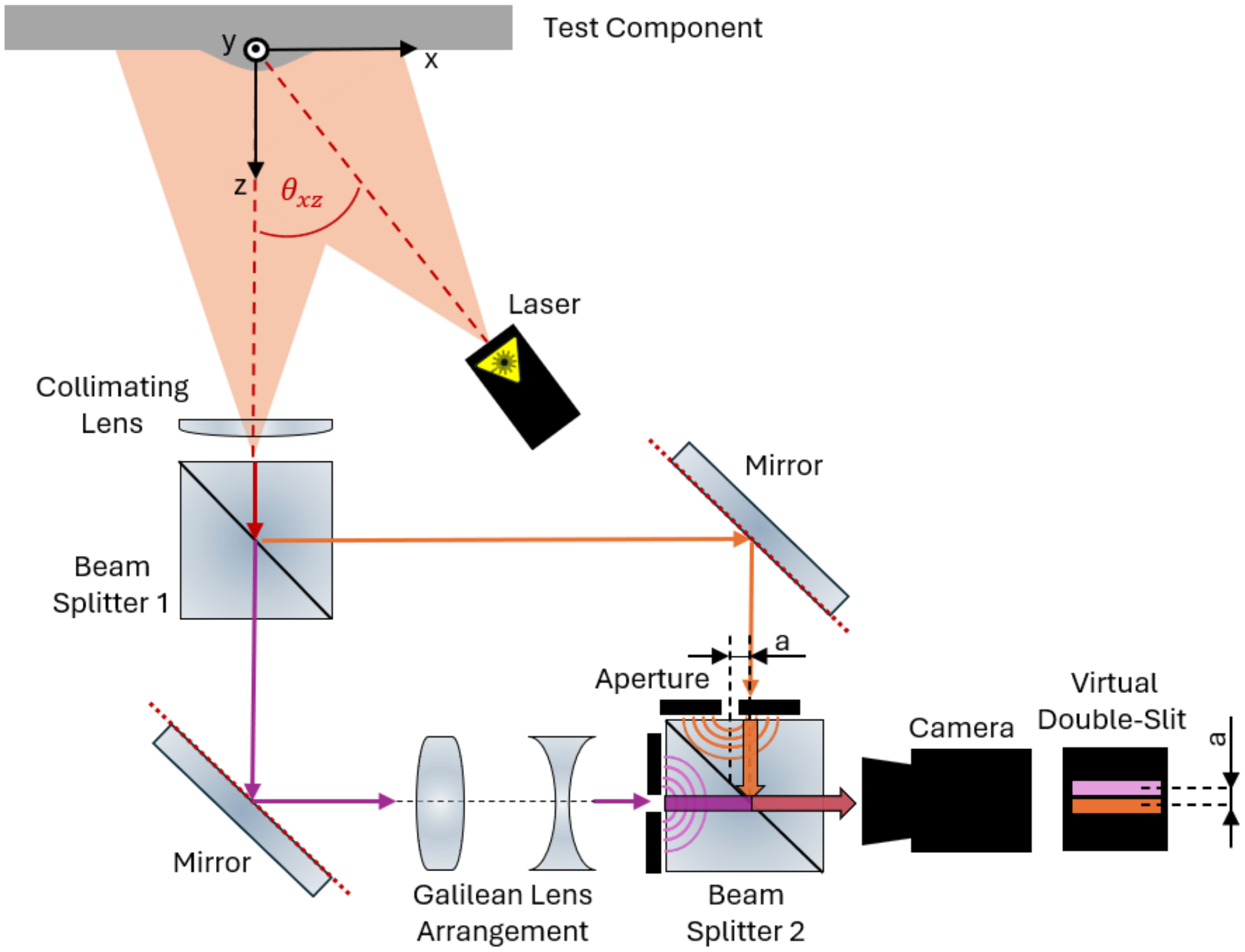

Fig. 1. Mach-Zehnder interferometer to implement radial shear. A Galilean lens arrangement in one interferometer arm introduces radial shear through relative image magnification. For SPS, two slit apertures are used, where one is placed off-center of the optical axis.

In shearography, the deformation-induced phase change between two neighboring object points $P$ and $Q$, is related to their relative displacement between two loading states [18], [19]. For radial shear, the corresponding sheared point $Q$ is obtained by shifting the object point $P$ along the radial direction originating from the center of the optical axis. The position of point $P$ is described using polar coordinates as

$$P = (r\cos\psi,\ r\sin\psi,\ z), \tag{2}$$

where $r$ and $\psi$ denote the radial and azimuthal coordinates, respectively. The corresponding point $Q$ in the radially sheared image is obtained by scaling the radial coordinate by the magnification factor $M$:

$$Q = (Mr\cos\psi,\ Mr\sin\psi,\ z). \tag{3}$$

The resulting local shear vector is given by

$$Q - P = ((M - 1)r\cos\psi,\ (M - 1)r\sin\psi,\ 0). \tag{4}$$

Accordingly, the radial shear displacement

$$\delta r_{\mathrm{s}} = (M - 1)r \tag{5}$$

is zero at the optical axis in the image center and increases linearly with the radial coordinate $r$. Using the first-order approximation commonly applied in shearography [4], [20], the phase relationship for radial shear is obtained as:

$$\Delta_{\mathrm{rad}} \approx \frac{2\pi}{\lambda}\left(A\frac{\partial u}{\partial r} + B\frac{\partial v}{\partial r} + C\frac{\partial w}{\partial r}\right)(M-1)r, \tag{6}$$

where $u$, $v$ and $w$ denote the Cartesian displacement components, $A$, $B$ and $C$ the corresponding sensitivity coefficients, and $\lambda$ the wavelength of the illumination light source. For radial shear, the obtained phase difference is proportional to the displacement gradient in the radial direction, and since the shear amount $\delta r_{\mathrm{s}}$ increases linearly with the radial coordinate $r$, the measurement sensitivity also increases from the image center towards the edge. For rotational shearing, the corresponding phase relationship can be written as [8]:

$$\Delta_{\mathrm{rot}} \approx \frac{2\pi}{\lambda}\left(A\frac{\partial u}{\partial \psi} + B\frac{\partial v}{\partial \psi} + C\frac{\partial w}{\partial \psi}\right)\delta\psi_{\mathrm{s}}. \tag{7}$$

While radial shearing provides sensitivity to displacement gradients in the radial direction, rotational shearing provides sensitivity to displacement gradients in the circumferential direction. The influence of the illumination and observation geometry is described by the sensitivity vector $\mathbf{S}$, which is defined as the difference between the observation and illumination vector [21]. In the present setup, the $z$-axis is normal to the object surface and points towards the camera. The vectors $\mathbf{e}_{\boldsymbol{o}}$ and $\mathbf{e}_{\boldsymbol{i}}$ denote the propagation directions of the observed and incident light, respectively. The observed light propagates from the object to the camera along the positive $z$-direction, so that $\mathbf{e}_{\boldsymbol{o}} = (0,0,1)$. The incident light propagates towards the object, that is in the negative $z$-direction, and is inclined by the angle $\theta_{xz}$ in the $x$-$z$ plane (Fig. 1), so that the $x$- and $z$-components of $\mathbf{e}_{\boldsymbol{i}}$ are negative. The sensitivity vector is thus given by

$$\mathrm{S} = \begin{pmatrix} A \\ B \\ C \end{pmatrix} = \boldsymbol{e}_{\boldsymbol{o}} - \boldsymbol{e}_{\boldsymbol{i}} = \begin{pmatrix} 0 \\ 0 \\ 1 \end{pmatrix} - \begin{pmatrix} -\sin\theta_{xz} \\ 0 \\ -\cos\theta_{xz} \end{pmatrix} \approx \begin{pmatrix} 0 \\ 0 \\ 2 \end{pmatrix}. \tag{8}$$

For near-normal illumination $\theta_{xz} \approx 0$, the in-plane coefficients $A$ and $B$ are assumed to be negligible, while the out-of-plane coefficient approaches $C \approx 2$. Substituting these sensitivity coefficients into the general phase equation (6) yields the out-of-plane phase equation for radial shear:

$$\Delta_{\mathrm{rad}} \approx \frac{2\pi}{\lambda} C \frac{\partial w}{\partial r}(M-1)r = \frac{4\pi}{\lambda}(M-1)r\frac{\partial w}{\partial r}, \tag{9}$$

and the out-of-plane phase equation for rotational shear

$$\Delta_{\mathrm{rot}} \approx \frac{4\pi}{\lambda}\frac{\partial w}{\partial \psi}\delta\psi_{s}. \tag{10}$$

## 3. Application of radial and rotational shear to non-destructive testing

To validate the setup presented in Fig. 1, the overpressure loaded specimen from [8] was investigated using an expanded Nd:YAG laser illumination with a wavelength of 532 nm. For the Galilean lens arrangement employed in the experimental setup, the resulting nominal magnification factor is $M = 1.125$. The specimen is examined in two loading states. In the loaded condition, the pressure is increased by $\Delta p = 3$ bar relative to the reference state. Fig. 2 shows the shearograms obtained from the spatial phase-shifting evaluation for linear and rotational shear a)-d), together with the new measurement result e), for radial shear. The results are presented for a qualitative comparison of the measurement sensitivity when different shear configurations are applied.

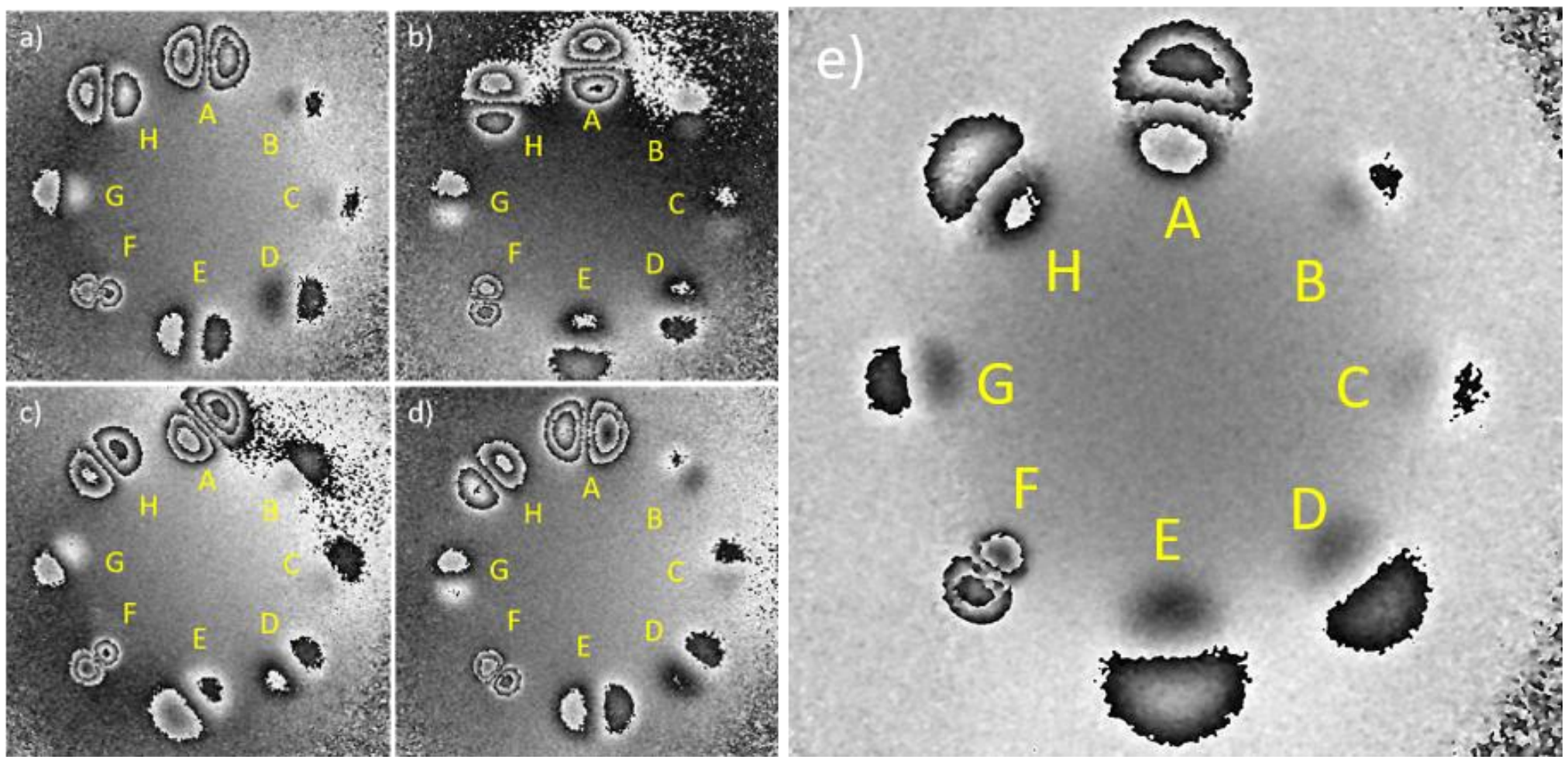

Fig. 2. Qualitative shearographic measurement results of an overpressure-loaded specimen ($\Delta p = 3\ bar$) for five different shear configurations. Previously published measurements [8] with a) linear shear amount of 5 mm in *x*-direction, b) 5 mm in *y*-direction, c) 5 mm in *xy*-direction and d) rotational shear amount of 10°. e) New measurement with radial shear amount ($M = 1.125$), corresponding to a shear displacement of approx. 4.4 mm at the 70 mm pitch circle diameter of the defects.

The measurement results show that the application of radial shear also enables the qualitative detection of all investigated defects, irrespective of their diameter and residual wall thickness (given in Fig. 3).

| Defect | Ø / t [mm] |
| --- | --- |
| A | 18 / 2 |
| B | 10 / 2 |
| C | 12 / 3 |
| D | 16 / 3 |
| E | 18 / 3 |
| F | 10 / 1 |
| G | 12 / 2 |
| H | 16 / 2 |

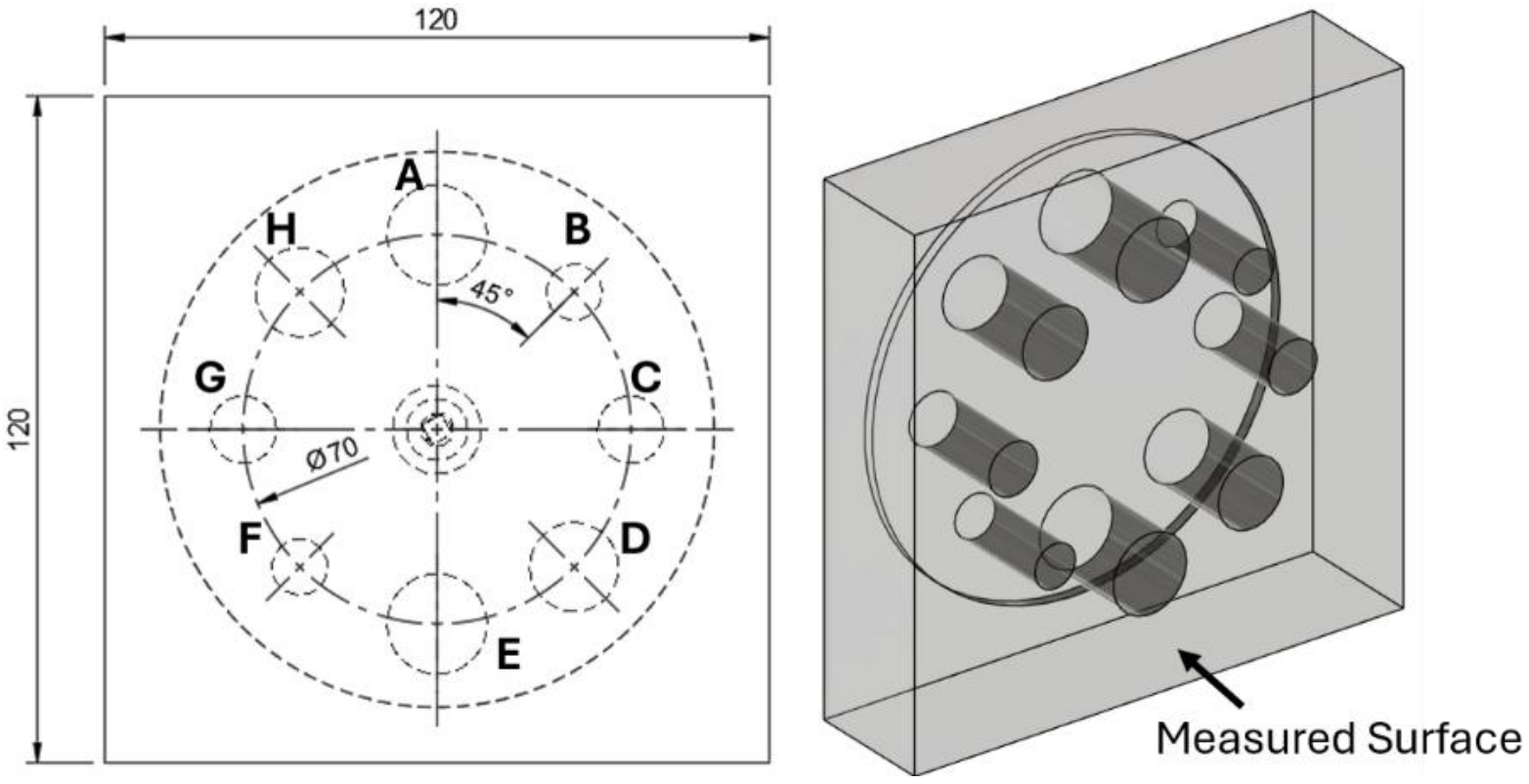

Fig. 3. Design of the specimen measured in Fig. 2 (dimensions in mm) with the circular defects A–H on a pitch circle diameter of 70 mm, introduced as flat-bottom holes from the rear side; Ø: defect diameter, t: residual wall thickness (G and H: t = 2 mm, corrected from [8]). The front view (measured surface) corresponds to the orientation of the shearograms in Fig. 2.

The circular defects appear as characteristic shearographic butterfly patterns. Since the obtained phase difference is proportional to the displacement gradient along the shear direction, rotational shear evaluates the gradient in tangential (azimuthal) direction around the image center as shown in Fig. 2 d). This implies an increased sensitivity to defects such as cracks that propagate radially. For radial shear, the displacement gradient is evaluated in radial direction. Defects whose extension is oriented perpendicular to the shear direction are therefore detected with higher sensitivity, whereas radially propagating defects are detected with reduced sensitivity. As a practical application of radial shear, the non-destructive testing of a radially bonded rubber-metal joint of a pulley torsional vibration damper (PTVD) is demonstrated in the following.

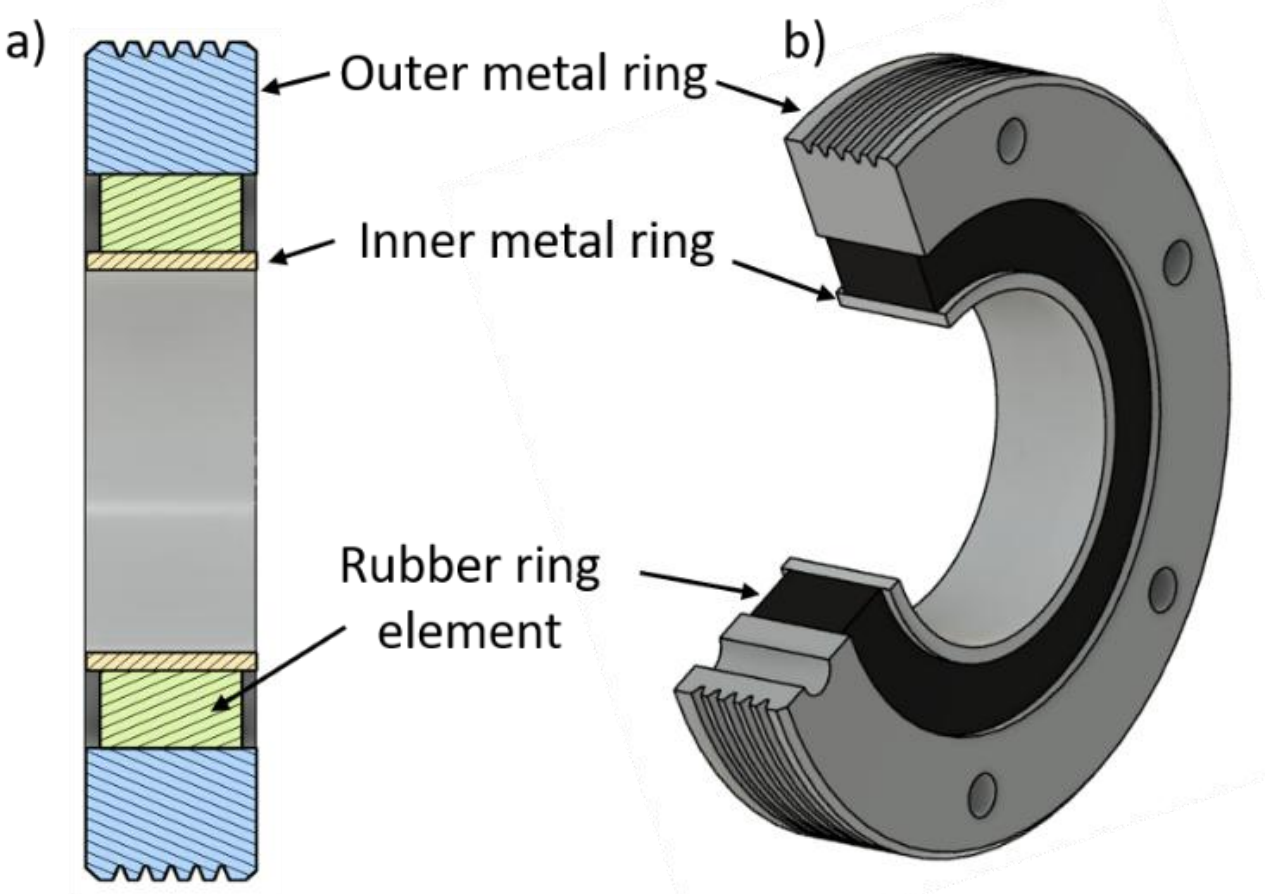

Fig. 4. Schematic of a PTVD: a) section view of the design consisting of an inner metal ring and an outer metal ring connected by a rubber ring element, b) sectional 3D view with the intermediate rubber ring.

In a PTVD, the elastomer layer connects the inner and the outer metal ring in radial direction and is therefore a critical functional element. The investigated specimens correspond in their basic design to the PTVD shown in Fig. 4. Since the damping performance relies on the stiffness and damping characteristics of the rubber layer [22], [23], defects within this layer or debonding at the rubber-metal interface are expected to alter the dynamic behavior of the PTVD and may thus reduce its effectiveness. The test object is thermally loaded by a halogen lamp with a power of 500 W at a distance of approximately 400 mm for 2 s. Subsequently, the reference image is recorded, and the measurement image is acquired 3 s later during the cooling process, corresponding to 5 s after the start of the thermal loading. Two specimens are compared, a defect-free reference part and a defective part in which two delaminations were introduced mechanically in the region of the inner rubber-metal bond. These debonds locally reduce the radial bond between the rubber layer and the inner metal ring. Since they are located on a diameter of approximately 70 mm, the radial shear at the defect positions amounts to approx. 4.4 mm, as in the previous measurement. The shearograms of the defective part employing different shear configurations are shown in Fig. 5 b)-d). For the measurement with linear shear, a shear amount of approx. 5 mm was applied, which is constant over the entire field of view and of a similar magnitude to the local radial shear amount in the bonding area.

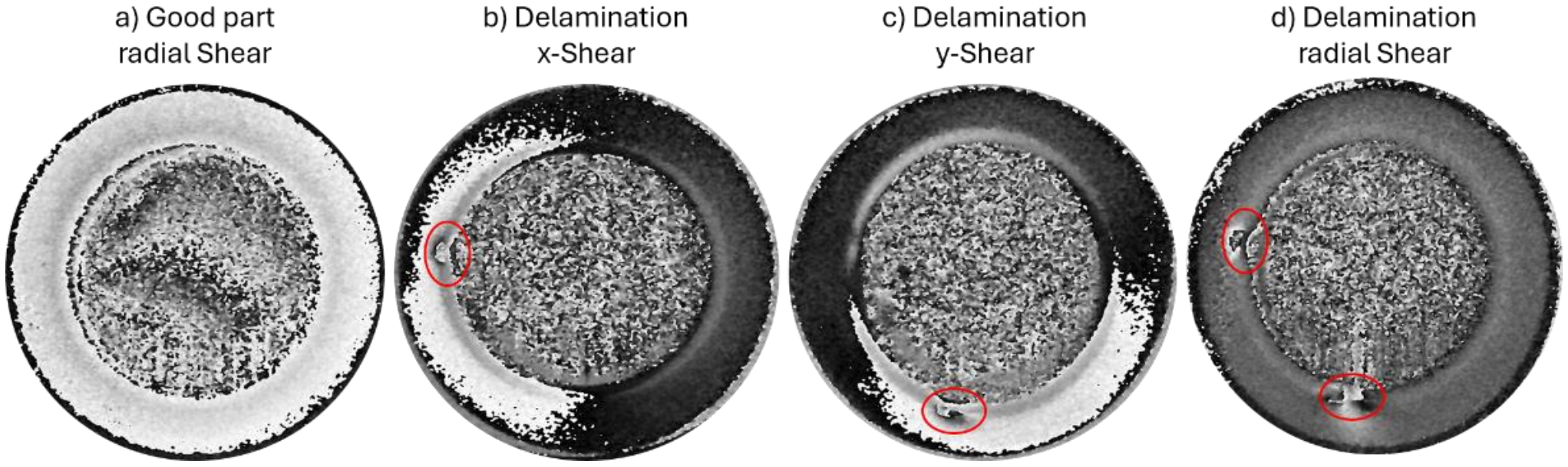

Fig. 5. Shearograms of the radially bonded rubber-metal joint of a thermally excited PTVD, recorded with linear and radial shear. a) Defect-free reference part, measured with radial shear, b)-d) defective part with two mechanically introduced delaminations (indications marked by red circles), measured with b) linear shear in x-direction, c) linear shear in y-direction, and d) radial shear.

For the defective part, the shearogram recorded with x-shear indicates only the delamination on the left b), and the one recorded with y-shear only the delamination at the bottom c), whereas with radial shear both defect indications, which are offset by 90°, are detected in a single measurement d). The direction dependence observed in Fig. 5 b) and c) can be explained by the fact that a linear shear has the same direction throughout the field of view, so that its orientation relative to the circular bond line changes along the circumference. A reliable assessment of the entire bond line with linear shear therefore requires several measurements, between which the specimen needs to be rotated. A radial shear, in contrast, is oriented perpendicular to the bond line at every circumferential position and is rotationally symmetric about the image center, so that all circumferential positions at a given radius are evaluated with the same shear. Consequently, delaminations can be detected with comparable sensitivity along the entire circumference, and the radial bonding condition between rubber and metal can be assessed in a single measurement.

To demonstrate the potential of SPS shearography employing radial and rotational shear for a further relevant application, the setup is applied to the full-surface inspection of cylindrical specimens in a single measurement and clamping position. For this purpose, the radial shear configuration shown schematically in Fig. 1 is extended by an internal conical mirror with an apex angle of 90°, as shown in Fig. 6 a). This arrangement allows the lateral surface of a cylindrical specimen to be inspected over its full area in a single measurement. For the demonstration, two specimens with subsurface grooves of different geometry were designed and additively manufactured from polylactic acid (PLA). The groove in specimen 1 (Fig. 6 b)) is oriented in the circumferential direction and is therefore expected to be best detectable with a shear in the axial direction (z-direction) of the cylinder, whereas the groove in specimen 2 (Fig. 6 c)) extends in the axial direction and is expected to be best detectable with a shear along the circumferential direction of the lateral surface.

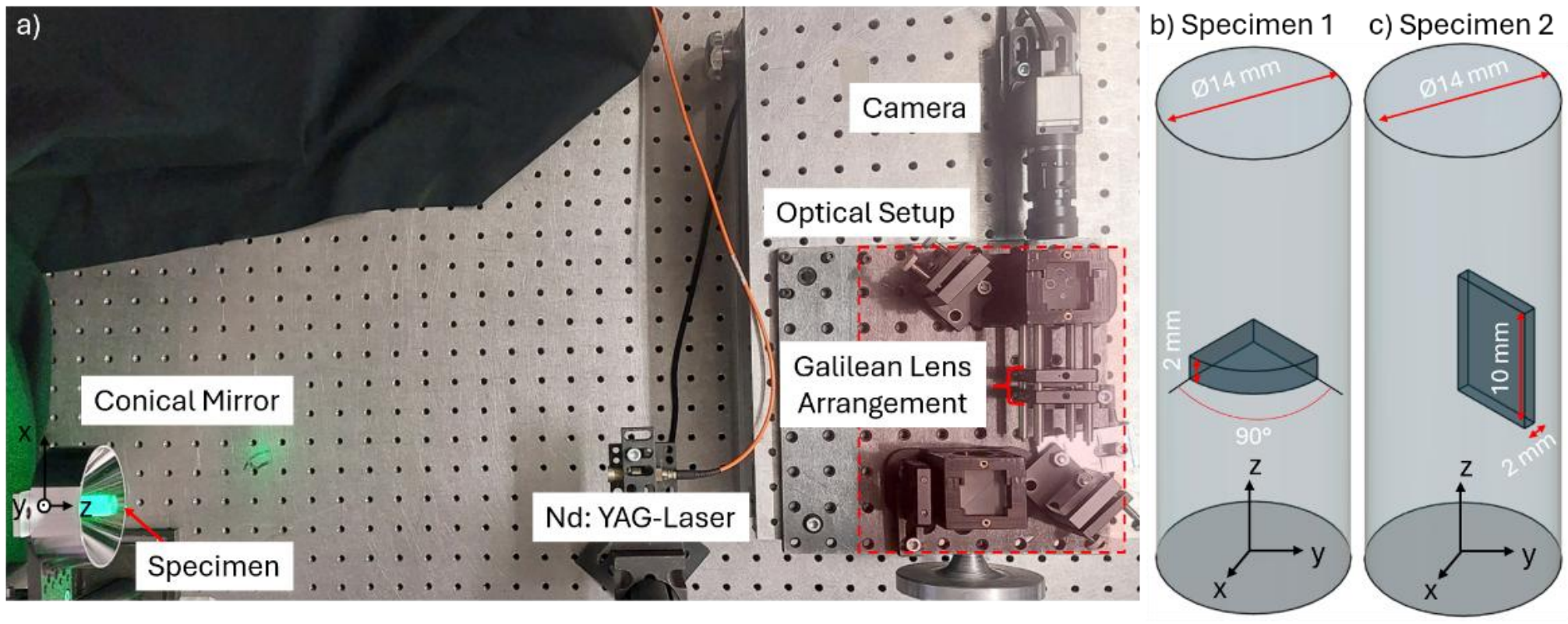

Fig. 6. a) Measurement setup for the shearographic inspection of the lateral surface of a cylindrical specimen. The radial shear is generated by the Galilean lens arrangement in one interferometer arm. b) Cylindrical specimen with a 2 mm wide defect extending over 90° in circumferential direction. c) Cylindrical specimen with a 2 mm wide defect extending 10 mm in axial z-direction.

The conical mirror is positioned coaxially with the cylindrical test object and observed along the common axis $z$. Fig. 7 a) shows a meridional section through the optical axis. Here, $R$ denotes the cylinder radius and $H$ the height of the imaged lateral surface. Since the specimen is inserted into the mirror opening, $r_{\text{in}} \approx R$.

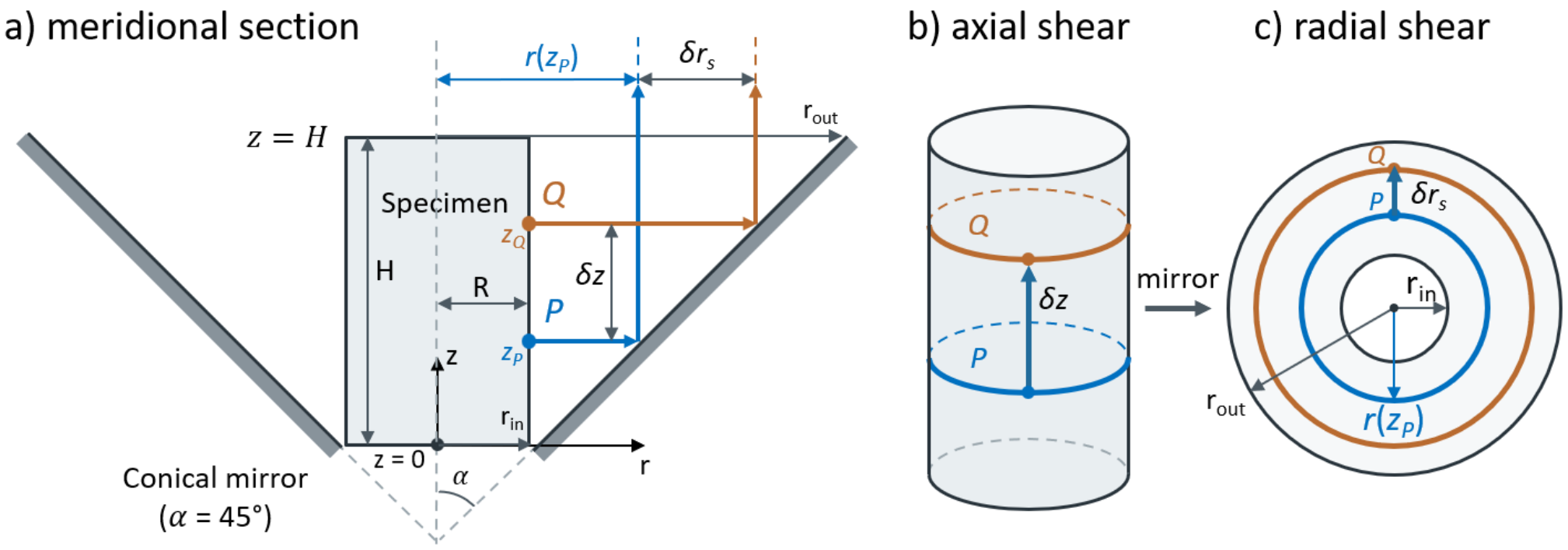

Fig. 7. Imaging of the lateral surface of a cylindrical specimen via a conical mirror. a) Meridional section through the optical axis. The radial shear $\delta r_s$ corresponds to the axial separation $\delta z$ between $P$ and the sheared point $Q$, b) axially sheared points $P$ and $Q$ on the lateral surface of the cylinder, c) radially sheared points in the annular image.

For $\alpha = 45°$, an axial viewing ray is reflected into the local radial direction, so that the object point at axial position $z$ is viewed at the mirror radius $r(z)$. The axial cylinder coordinate $z$ is thus mapped onto the radial coordinate $r$ of the annular image,

$$r(z) = r_{\text{in}} + z, \tag{11}$$

whereas the azimuthal coordinate $\psi$ remains unchanged. With the radial shear amount $\delta r_{\text{s}} = (M - 1)r$ from Eq. (5), the sheared counterpart $Q$ of a point $P$ is located at the height $z_Q = z_P + \delta z$, where

$$\delta z = z_Q - z_P = \delta r_{\text{s}} = (M - 1)(r_{\text{in}} + z_P). \tag{12}$$

A valid shearographic evaluation requires both $P$ and its sheared point $Q$ to lie within the imaged lateral surface, which is the case for $r_{\text{in}} \leq r(z_P)$ and $r(z_Q) = M\, r(z_P) \leq r_{\text{out}}$, where $r_{\text{out}} = r_{\text{in}} + H$ denotes the outer mirror radius. In contrast, a rotational image shear $\delta\psi_{\text{s}}$ corresponds to a shear amount along the circumferential direction on the lateral surface. Since the arc length on the cylinder with radius $R$ is $s = R\psi$, the circumferential shear amount is

$$\delta s = R\, \delta\psi_{\text{s}}. \tag{13}$$

Consequently, the rotational shear is constant over the entire lateral surface, whereas the radial shear produces an axial shear amount that increases linearly from $(M - 1)r_{\text{in}}$ at the lower edge towards the upper edge of the imaged surface.

In the experimental investigation applying the proposed method for non-destructive testing, the cylindrical specimens (Fig. 6 b) and c)) are thermally loaded for 2 s by a 500 W halogen lamp, which is held manually and centered in front of the conical mirror at a distance of approximately 300 mm. The reference image is recorded 3 s after the start of the thermal loading, once the lamp has been removed from the field of view, and the measurement image is acquired 3 s later during the cooling process, that is 6 s after the start of the thermal loading. Figure 8 shows the measurement results, with the annular shearograms obtained by conical mirror imaging on the left and the corresponding 2D unwrapping of the lateral surface on the right. For visualization, the annular shearograms (Fig. 8, left) were additionally transformed from polar to rectangular coordinates using the open-source library OpenCV [24] (Fig. 8, right), with the circumferential angle on the horizontal axis and the axial position on the vertical axis. The axial scale in Fig. 8 was calculated from the measured diameter of the specimen and the outer diameter of the mirror surface, assuming $r_{\text{in}} = R$ and a linear increase of $z$ from the inner to the outer radius of the annular image according to Eq. (11). The scaling of these representations is approximate, as their primary purpose is to illustrate the locations of the indications on the lateral surface. For the qualitative detection of defects, which is the aim of this work, the annular shearograms already provide all necessary information, while the unwrapped representations serve to improve visualization. Additionally, for a spatial visualization, the 2D unwrapped images were mapped onto a cylinder with the measured specimen diameter and mirror height, and the end face visible in the center of the annular image onto its top face (Fig. 9).

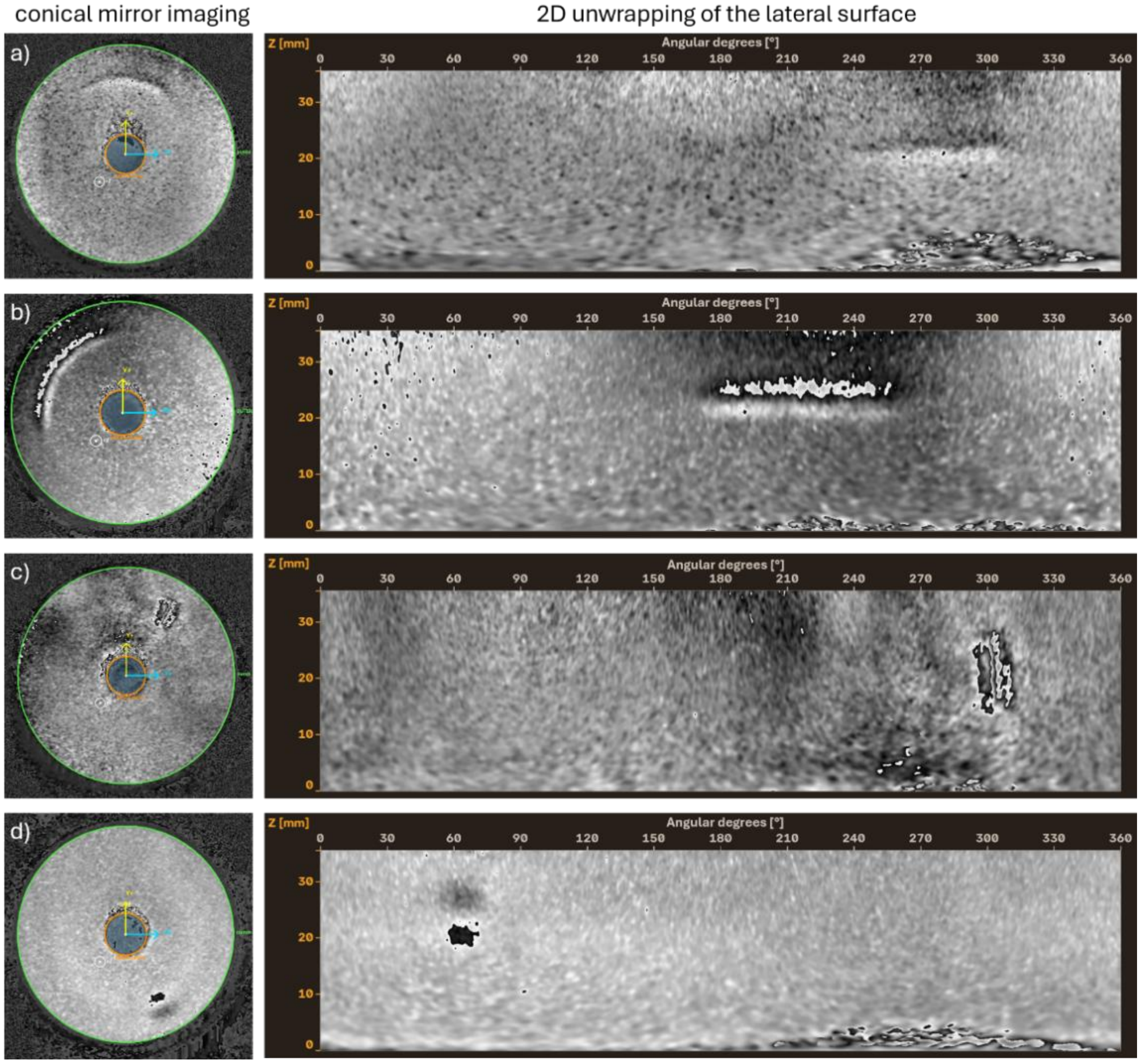

Fig. 8. Shearographic measurement results for rotational and radial shear. Left column: annular shearograms obtained by conical mirror imaging, right column: 2D unwrapping of the lateral surface. Specimens 1 and 2 are shown in Fig. 6 b) and c), respectively. Results a) and b) were obtained on specimen 1, c) and d) on specimen 2, using rotational shear ($\delta\psi_s = 10°$) in a) and c) and radial shear ($M = 1.125$) in b) and d).

The measurement results demonstrate that SPS shearography employing radial and rotational shear with a conical mirror can be applied advantageously to inspect the entire lateral surface of a cylindrical specimen non-destructively in a single clamping position. Due to the imaging by the conical mirror, the rotational shear of the optical setup produces a constant circumferential shear along the lateral surface, whereas the radial shear results in an axial shear that increases linearly in the $z$-direction. The selected defect geometries of the two specimens show that narrow subsurface grooves propagating along the cylinder axis are detected with increased sensitivity using rotational shear, i.e. circumferential shear (Fig. 8 c), Fig. 9 b1)), whereas subsurface grooves extending along the circumference at a constant axial position appear with increased sensitivity in the measurement result when radial shear, i.e. axial shear, is applied (Fig. 8 b), Fig. 9 a2)).

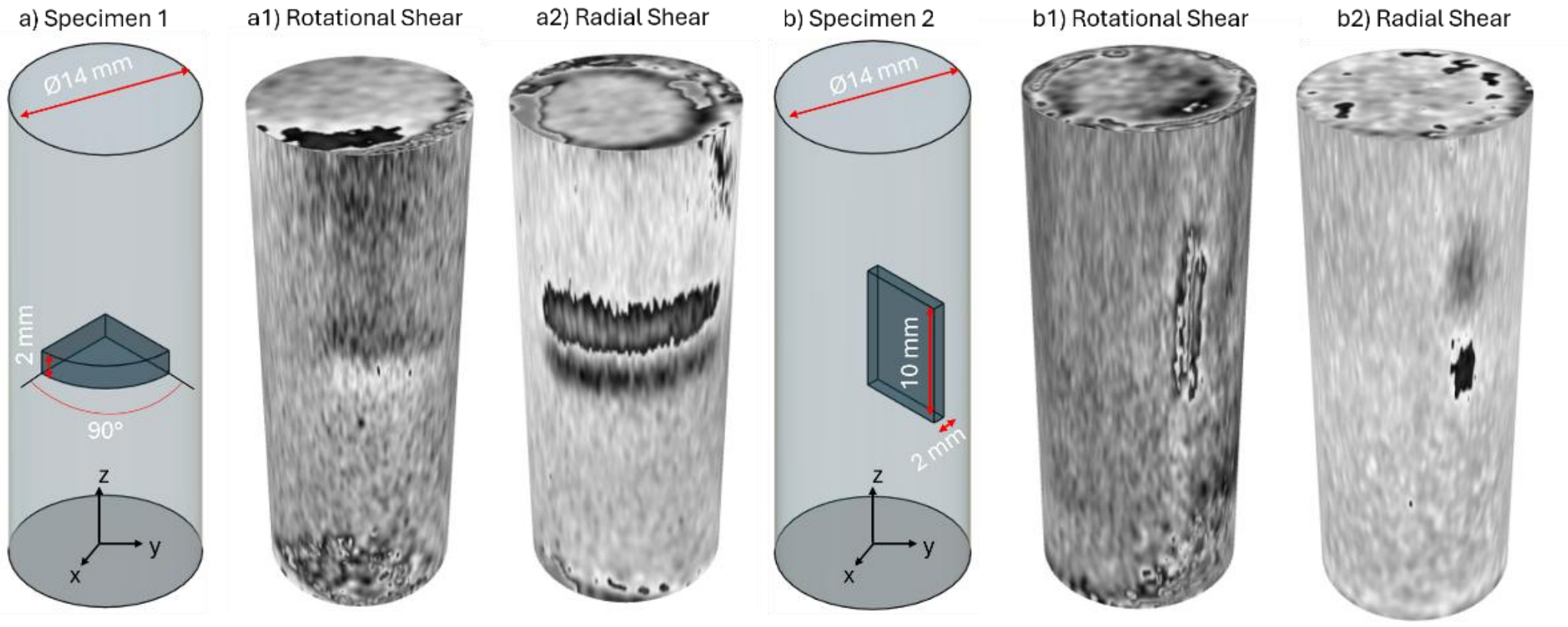

Fig. 9. Design of the specimens and the respective measurement results for rotational and radial shear, displayed on the cylinder surface as 3D visualization. a) Specimen 1 with a 2 mm wide subsurface groove extending over a circumferential angle of 90°, measured with a1) rotational and a2) radial shear. b) Specimen 2 with a subsurface groove extending 10 mm in the z-direction, measured with b1) rotational and b2) radial shear.

## 4. Conclusion

In this work, an optical setup is presented that enables SPS measurements with radial shear by means of a Galilean lens arrangement in a Mach-Zehnder interferometer. To demonstrate the sensitivity of the new radial shear arrangement, the results from [8] are complemented by a measurement with radial shear. The results confirm that the detectability of defects depends on their orientation relative to the shear direction. Consequently, rotational shear is particularly suited for radially oriented defects such as radial propagating cracks, whereas radial shear is particularly suited for circumferentially oriented defects. Furthermore, the measurements on a PTVD demonstrate that radial shear is well suited for the detection of delaminations along the circular rubber-metal bond line in a single measurement (Fig. 5). Since the radial shear is rotationally symmetric about the image center, all circumferential positions at a given radius are evaluated with the same shear amount, so that the bonding condition can be assessed without re-clamping or repositioning the specimen.

By extending the setup with an internal conical mirror with an apex angle of 90°, the entire lateral surface of cylindrical specimens can be inspected in a single measurement. Compared with the sequential inspection of individual surface sections, this offers a considerable time advantage, since the specimen neither has to be re-clamped nor measured at several angular positions. Due to the imaging by the conical mirror, rotational shear produces a constant circumferential shear on the lateral surface, whereas radial shear produces an axial shear that increases along the cylinder axis. Accordingly, defects extending along the cylinder axis are detected more clearly using rotational shear, and defects extending along the circumference using radial shear (Fig. 8). In the current radial shear setup, the shear increases linearly with the distance from the image center. A pair of a plano-concave and a plano-convex axicon is expected to generate a constant radial shear amount instead, as presented in [25]. Its implementation is also part of ongoing work and would result in a constant axial shear on the lateral surface in measurements with the conical mirror, analogous to the circumferential shear, and thus in a constant measurement sensitivity over the entire measured area. The reflective surface of the conical mirror used in this work is polished and chrome-plated. A conical mirror with improved surface quality and a reflective coating optimized for the applied wavelength in the visible spectral range is expected to improve the image quality and will be investigated in future work. A further advantage of the conical mirror arrangement is that the top face of the cylinder is imaged simultaneously and can thus be inspected in the same measurement. In this work, the evaluation focuses on the lateral surface, since both shear amounts decrease towards the image center and remain considerably smaller on the top face than on the lateral surface. In addition, the transition zone between the two surfaces cannot be reliably evaluated, as the radial shear superimposes points of both surfaces there. Nevertheless, the simultaneous inspection of the top face and the lateral surface in a single measurement offers considerable potential, in particular for specimens with larger diameters, which will be investigated in future work. A particularly promising application of the presented conical-mirror approach with rotational and radial shear is the inspection of outer and inner surfaces of cylindrical components such as pipes and tubes, using an internal or external conical mirror, respectively. Future studies should investigate suitable loading methods, such as pneumatic or thermal excitation, as well as the detectability of representative defects of different geometries and orientations. Moreover, the ability to selectively realize both rotational and radial shear within a single measurement system would considerably expand the range of detectable defect types and improve the applicability of shearography to the inspection of rotationally symmetric components, and should therefore be further investigated.

**Funding.** German Society for Non-Destructive Testing (DGZfP-SP-01-26).

**Acknowledgment.** The authors thank the German Society for Non-Destructive Testing for supporting V. Bastgen through a scholarship from the DGZfP Scholarship Programme.

**Disclosures.** The authors declare no conflicts of interest.

**Data availability.** Data underlying the results presented in this paper are not publicly available at this time but may be obtained from the authors upon reasonable request.

1. C. Petry and M. Schuth, “Multi-wavelengths Michelson interferometer based spatial phase shift shearography with color camera,” SAE Int. J. Adv. Curr. Pract. Mobil. **1**(3), 1333–1344 (2019).
2. Q. Zhao, X. Dan, F. Sun, *et al.*, “Digital shearography for NDT: phase measurement technique and recent developments,” Appl. Sci. **8**(12), 2662 (2018).
3. R. S. Sirohi, “Shearography and its applications – a chronological review,” Light Adv. Manuf. **3**, 1 (2022).
4. W. Buerakov, Interferometrische Bauteilprüfung, Schadenserkennung und Ermittlung der modalen Parameter mittels dynamischer Belastung, Ph.D. dissertation (Saarland University, 2016).
5. B. Zhang, F. Sun, L. Yang, *et al.*, “Spatial-light-modulator-based dual shearing direction shearography,” Appl. Opt. **59**(35), 11080–11086 (2020).
6. Y. Wang, K. Xu, S. Wu, *et al.*, “Rapid one-shot dual-shearing digital shearography using a spatial light modulator,” Appl. Opt. **62**(20), 5360–5368 (2023).
7. F. Sun, X. Dan, P. Yan, *et al.*, “A spatial-phase-shift-based defect detection shearography system with independent adjustment of shear amount and spatial carrier frequency,” Opt. Laser Technol. **124**, 105956 (2020).
8. V. Bastgen, M. Schuth, and G. von Freymann, “Mach-Zehnder-based rotational shearing interferometer for non-destructive testing using spatial-phase-shifting shearography,” Opt. Express **34**(18), 34271–34284 (2026).
9. C. Petry and M. Schuth, “Mach-Zehnder-Interferometer Aufbau mit virtuellem Doppelspalt für Shearografie mit räumlichem Phasenschieben bei variablem Shear,” in *ZfP heute: Wissenschaftliche Beiträge zur Zerstörungsfreien Prüfung 2020* (DGZfP, 2020), pp. 46–51.

10. B. Liu, X. Guo, G. Qi, *et al.*, “Quality evaluation of rubber-to-metal bonded structures based on shearography,” Sci. China Phys. Mech. Astron. **58**(7), 074202 (2015).
11. M. Waqar, A. M. Memon, M. Sabih, *et al.*, “Composite pipelines: analyzing defects and advancements in non-destructive testing techniques,” Eng. Fail. Anal. **157**, 107914 (2024).
12. Y. Ye, K. Ma, H. Zhou, *et al.*, “An automated shearography system for cylindrical surface inspection,” Measurement **135**, 400–405 (2019).
13. X. Xie and Z. Zhou, “Shearographic nondestructive testing for high-pressure composite tubes,” SAE Technical Paper 2018-01-1219 (2018).
14. A. Albertazzi G., M. Viotti, and F. Broetto, “Speckle interferometry in polar and cylindrical coordinates: configurations and engineering applications,” Meas. Sens. **38**, 101779 (2025).
15. F. J. Macedo, M. E. Benedet, A. V. Fantin, *et al.*, “Inspection of defects of composite materials in inner cylindrical surfaces using endoscopic shearography,” Opt. Lasers Eng. **104**, 100–108 (2018).
16. C. Joenathan and R. Torroba, “Simple electronic speckle-shearing-pattern interferometer,” Opt. Lett. **15**(20), 1159–1161 (1990).
17. S. Wu, C. Li, H. Xie, *et al.*, “Radial shearing speckle pattern interference system based on a spatial light modulator,” Appl. Opt. **60**(20), 5953–5958 (2021).
18. M. Schuth, *Aufbau und Anwendung der Shearografie als praxisgerechtes, optisches Prüf- und Messverfahren zur Dehnungsanalyse, Qualitätssicherung und Bauteiloptimierung*, Fortschritt-Berichte VDI, Reihe 8, Nr. 539 (VDI-Verlag, 1996).
19. Y. Y. Hung, “Shearography: a novel and practical approach for nondestructive inspection,” J. Nondestruct. Eval. **8**(2), 55–67 (1989).
20. J. A. Leendertz and J. N. Butters, “An image-shearing speckle-pattern interferometer for measuring bending moments,” J. Phys. E: Sci. Instrum. **6**(11), 1107–1110 (1973).
21. Y. Gan and W. Steinchen, “Speckle methods,” in *Springer Handbook of Experimental Solid Mechanics*, W. N. Sharpe, ed. (Springer, 2008), pp. 655–673.
22. L. Manin, R. Dufour, and S. Schultz, “Pulley torsional vibration damper characterization,” Mech. Ind. **14**(2), 151–155 (2013).
23. C. Silva, L. Manin, R. G. Rinaldi, *et al.*, “Dynamics of torsional vibration damper (TVD) pulley, implementation of a rubber elastomeric behavior, simulations and experiments,” Mech. Mach. Theory **142**, 103583 (2019).
24. G. Bradski, “The OpenCV library,” Dr. Dobb’s J. Softw. Tools **25**(11), 120–125 (2000).
25. O. Bryngdahl, “Shearing interferometry with constant radial displacement,” J. Opt. Soc. Am. **61**(2), 169–172 (1971).